\documentclass{article}
\usepackage{amsmath,graphicx,hyperref}

\usepackage{cite}
\usepackage{amssymb,amsfonts}
\usepackage{arydshln}
\usepackage[T1]{fontenc}
\usepackage{xcolor}
\def\BibTeX{{\rm B\kern-.05em{\sc i\kern-.025em b}\kern-.08em
    T\kern-.1667em\lower.7ex\hbox{E}\kern-.125emX}}

\usepackage {booktabs}
\definecolor{EMgray}{gray}{0.45}

\makeatletter

\twocolumn
\def\maketitle{\par
 \begingroup
 \begin{NoHyper}%
 \def\thefootnote{}
 \def\@makefnmark{\hbox
 {$^{\@thefnmark}$\hss}}
 \twocolumn[\@maketitle]\@thanks
 \end{NoHyper}%
 \endgroup
 \setcounter{footnote}{0}
 \let\maketitle\relax
 \let\@maketitle\relax
 \gdef\thefootnote{\arabic{footnote}}\gdef\@@savethanks{}%
 \gdef\@thanks{}\gdef\@author{}\gdef\@title{}\let\thanks\relax}

\def\@maketitle{\newpage
 \null
 \vskip 2em \begin{center}
 {\large \bf \@title \par} \vskip 1.5em {\large \lineskip .5em
\begin{tabular}[t]{c}\@name \\ \@address
 \end{tabular}\par} \end{center}
 \par
 \vskip 1.5em}

\def\title#1{\gdef\@title{#1}}
\def\name#1{\gdef\@name{#1\\}}
\def\address#1{\gdef\@address{#1}}

\let\@@savethanks\thanks
\def\thanks#1{\gdef\thefootnote{}\@@savethanks{#1}}

\def\@sect#1#2#3#4#5#6[#7]#8{
   \refstepcounter{#1}\edef\@svsec{\csname the#1\endcsname.\hskip 0.6em}
       \begingroup \ifnum #2=1\bf\centering
          {\interlinepenalty \@M
             \@svsec #8\par}\else\ifnum #2=2\bf
          \noindent{\interlinepenalty \@M \@svsec #8\par}\else\it
          \noindent{\interlinepenalty \@M
             \@svsec #8\par}\fi\fi\endgroup
       \csname #1mark\endcsname{#7}\addcontentsline
         {toc}{#1}{\protect\numberline{\csname the#1\endcsname} #7}
     \@tempskipa #5\relax
     \@xsect{\@tempskipa}}

\def\abstract{\begin{center}
{\bf Abstract\vspace{-.5em}\vspace{0pt}}
\end{center}}

\def\thebibliography#1{\section{References}\list
 {[\arabic{enumi}]}{\settowidth\labelwidth{[#1]}\leftmargin\labelwidth
 \advance\leftmargin\labelsep
 \usecounter{enumi}}
 \def\newblock{\hskip .11em plus .33em minus .07em}
 \sloppy\clubpenalty4000\widowpenalty4000
 \sfcode`\.=1000\relax}

\long\def\@makecaption#1#2{
 \vskip 10pt
 \setbox\@tempboxa\hbox{#1. #2}
 \ifdim \wd\@tempboxa >\hsize #1. #2\par \else \hbox
to\hsize{\hfil\box\@tempboxa\hfil}
 \fi}

\def\fnum@figure{{\bf Fig.\ \thefigure}}
\def\fnum@table{{\bf Table \thetable}}

\makeatother

\title{MMAX-ja: A Japanese Audio Benchmark that Localizes, Extends, and Audits Its Source Benchmarks}

\name{\emph{Daisuke Niizumi,
Yukiya Hono,
Haesung Jeon,
Ryo Sato,
Hayato Futami,
Quentin Jodelet,}\\
\emph{Yu Nakagome,
Yuki Ito,
Yusuke Fujita,
and
Yui Sudo}
\thanks{This research was conducted by Noetra Corp., under FRONTia, a Japanese national program led by METI and NEDO.}
}
\address{Noetra Corp., Tokyo, Japan}

\begin{document}
%
\maketitle

\begin{abstract}
Standard benchmarks broadly evaluate large audio-language models (LALMs). However, regional audio understanding falls outside their scope. This paper proposes MMAX-ja, a Japanese audio understanding benchmark suite that extends MMAU, MMAU-Pro, and MMAR with regional sounds. MMAX-ja localizes the three benchmarks into Japanese (7305 items) to test universal audio understanding, and extends them with 775 items using Japanese-sourced audio to test how that understanding applies to regional sounds. A human-in-the-loop process with LLM-human quality gates translates and generates the items. Its cross-lingual verification also audits the original benchmarks, uncovering 394 questionable items that distort sub-category scores and 231 local-knowledge items that add difficulty beyond listening. Evaluations of five LALMs confirm that scores stay consistent across translation, and that the extended items assess audio understanding of regional sounds. We release our benchmark to foster reliable LALM evaluation in the Japanese context.
\end{abstract}
\section{Introduction}
\label{sec:intro}

Despite the growing role of AI as regional infrastructure, large audio-language model (LALM) evaluation heavily relies on global benchmarks in English \cite{mmau_2025, mmau_pro_2026, mmar_2025}, limiting their ability to assess regional audio understanding in the target language.
However, naive regional adaptation may end up testing trivial local knowledge rather than genuine audio perception, a failure mode we examine in Section~\ref{sec:exp:culture}.

We argue that benchmarking regional audio understanding requires more than answering target-language questions. It should test how well universal auditory perception generalizes to regional sounds. Ultimately, a model should demonstrate the ability to perceive and describe human activities, natural and urban dynamics, and musical attributes across global and regional soundscapes in the target language.

To this end, we present {MMAX-ja}, a benchmark suite designed to evaluate Japanese audio understanding and how universal auditory concepts apply to regional sounds. MMAX-ja localizes MMAU, MMAU-Pro, and MMAR into Japanese (7305 items) and adds 775 Japanese-sourced audio items, totaling 8080 items translated and generated via a human-in-the-loop pipeline with LLM-human quality gates.

Comprehensive evaluations across multiple LALMs confirm MMAX-ja's soundness along two axes: scores on original items stay consistent across translation, unlike text benchmarks susceptible to translation noise \cite{spanish_mmlu_2024, icelandic_who_2026, translation_errors_2026} (Section~\ref{sec:exp:validity}); and the extended items show the same trend across models, supporting the validity of the extension (Section~\ref{sec:exp:data-source}).

Furthermore, our inspection pipeline systematically audits upstream benchmarks, uncovering questionable (e.g., no correct answer) or local-knowledge (e.g., asking local music trivia) items that introduce evaluation noise and impair sub-category analysis \cite{all_that_glitters_2026, mmlu_redux_2025}. Together with our extended items, which remain grounded in listening, these findings support our design principles (Sections~\ref{sec:exp:data-source}--\ref{sec:exp:culture}).

Our contributions are threefold:
\begin{enumerate}
    \setlength{\itemsep}{0pt}\setlength{\parsep}{0pt}\setlength{\topsep}{0pt}
    \item MMAX-ja, which localizes MMAU, MMAU-Pro, and MMAR into Japanese and extends them with Japanese audio\footnote{\href{https://huggingface.co/datasets/noetra/MMAX-ja}{huggingface.co/datasets/noetra/MMAX-ja}}; the recipe is language-agnostic in design.
    \item Cross-lingual verification as a benchmark audit, which uncovers questionable items in the upstream benchmarks; our curated list helps reduce evaluation noise.
    \item The first quantitative evidence on these benchmarks that local-knowledge items can distort scores, extending findings from text benchmarks \cite{global_mmlu_2025}. 
\end{enumerate}

\section{Related Work}
\label{sec:related_work}

\noindent\textbf{Audio understanding benchmarks.}
MMAU \cite{mmau_2025}, MMAU-Pro \cite{mmau_pro_2026}, and MMAR \cite{mmar_2025} serve as de facto standards for cross-modal audio, music, and speech reasoning, but their English-only items limit regional assessment. Recent studies also raise validity concerns: vulnerability to option ordering and paraphrasing \cite{robustness_lalm_2026}, audio-unsolvable items \cite{all_that_glitters_2026}, and superficial score gains via text-only fine-tuning \cite{omni_r1_2025}.

\vspace{2pt}
\noindent\textbf{Benchmark localization and cultural bias.}
In text domains, machine translation noise frequently compromises benchmark validity \cite{spanish_mmlu_2024, icelandic_who_2026, translation_errors_2026}, and reliance on culture-specific knowledge alters model rankings \cite{global_mmlu_2025}.
In audio, target-language benchmarks exist for Korean \cite{kvoicebench_2026}, Japanese \cite{zhao2026speechworthy}, and Persian \cite{parsa_bench_2026}, alongside multilingual \cite{exam2_2026} and multicultural \cite{globeaudio_2026} audio benchmarks. None of them, however, provides a faithful counterpart of the three benchmarks. EXAM$^2$ \cite{exam2_2026} translates MMAU for testing but MMAR only for training, while KMMAU \cite{kvoicebench_2026} writes new items instead of translating.

\vspace{2pt}
\noindent\textbf{Benchmark auditing.}
ORCA \cite{orca2025} manually audited MMAU and MMAR, revealing defects even in MMAU's officially revised version. However, it covers only a small part of MMAU-Pro, and it converts multiple-choice questions into open-ended formats, leaving their options unexamined. Inspired by MMLU-Redux \cite{mmlu_redux_2025}, our cross-lingual verification instead examines all items of the three benchmarks, about three times as many as ORCA, including their options, as part of the translation pipeline rather than a standalone audit.

\section{MMAX-ja}
\label{sec:mmax-ja}

\begin{figure}[t]
\begin{center}
\includegraphics[width=\columnwidth]{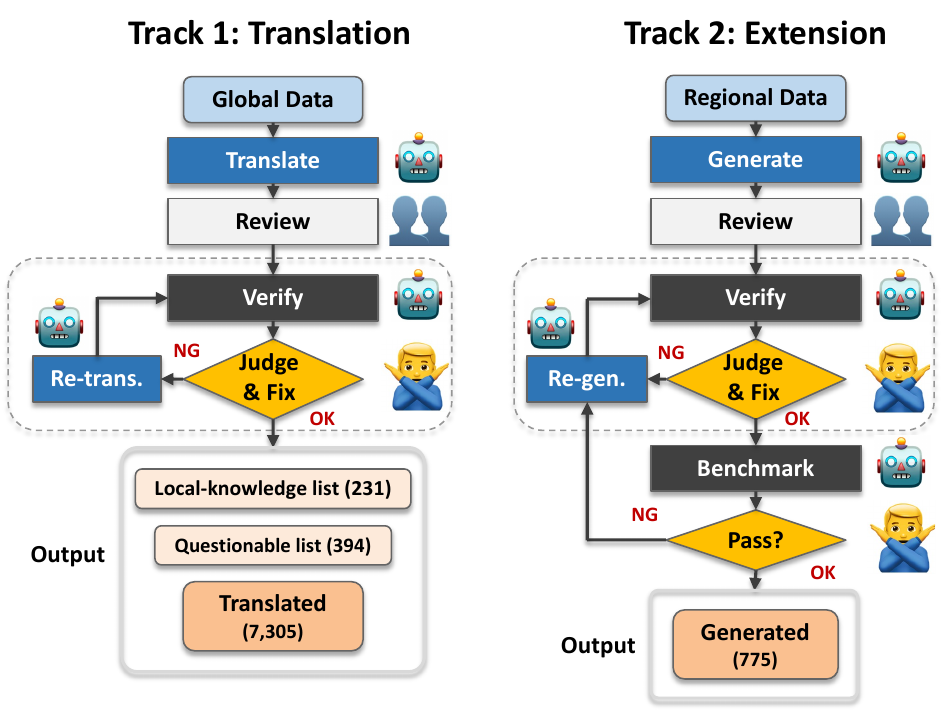}
\end{center}
\vspace{-0.7cm}
\caption{Overview of the MMAX-ja construction tracks.}\label{fig:overview}
\vspace{-0.4cm}
\end{figure}

MMAX-ja is a suite of three benchmarks, MMAU-ja, MMAR-ja, and MMAU-Pro-ja, which localizes MMAU~\cite{mmau_2025}, MMAU-Pro~\cite{mmau_pro_2026}, and MMAR~\cite{mmar_2025} into Japanese and extends them with items on sounds sourced from Japan.
Fig.~\ref{fig:overview} illustrates these processes as Translation and Extension tracks.

For the Extension track, we use three Japanese-sourced sound corpora: (1) environmental sounds from ``100 Soundscapes of Japan'' (INCE-J)~\cite{incej_sound100}; (2) JVS-MuSiC~\cite{tamaru2020jvsmusic}, a multi-singer Japanese singing corpus; and (3) PJS~\cite{koguchi2020pjs}, a phoneme-balanced single-singer Japanese singing corpus.

\vspace{2pt}
\noindent\textbf{Design principles.}
Benchmarks for Japanese speech and semantic understanding already exist~\cite{zhao2026speechworthy, voicebench_ja}, so we deliberately exclude them from the extension.

This benchmark does not test trivial local knowledge. It tests whether audio understanding applies to regional sounds. Our extended items therefore avoid very specific local knowledge (e.g., the church a bell belongs to). As Section~\ref{sec:exp:culture} indicates, such items add difficulty beyond listening and can distort scores.

\begin{table}[t]
\centering
\footnotesize
\setlength{\tabcolsep}{4pt}
\caption{MMAX-ja composition.}
\vspace{3pt}
\label{tab:composition}
\begin{tabular}{lccccc r}
\toprule
 & & & \multicolumn{3}{c}{MMAU-Pro-ja} & \\[-0.5ex]
\cmidrule(lr){4-6}
 & MMAU-ja & MMAR-ja & MCQ & IF & Open & Total \\
\midrule
Translated & 1000 & 1000 & 4593 & 87 & 625 & 7305 \\
Extended   & 250   & 250   & 275   & 0  & 0   & 775   \\
Total      & \textbf{1250} & \textbf{1250} & \textbf{4868} & \textbf{87} & \textbf{625} & \textbf{8080} \\
\bottomrule
\end{tabular}
\vspace{-5pt}
\end{table}


\subsection{Composition}

MMAX-ja totals 8080 items (Table~\ref{tab:composition}), with 7305 localized from the three original benchmarks (for MMAU, its publicly available test-mini subset) and 775 newly constructed from three Japanese audio sources (1.5 hours of unique audio). The benchmark uses 7980 unique audio files in total.
Clips are kept intact, and items are translated even when flawed, to keep the original intent.

Speech items keep their English audio. For MMAU-Pro's instruction-following (IF) tasks, models follow Japanese text instructions and answer in English, so the original IF metrics apply unchanged.

INCE-J distributes 100 environmental soundscapes designated by Japan's Ministry of the Environment. We wrote 600 items on general listening comprehension of acoustic properties, asking models to infer recording environments, source materials, or biological activity.

Singing voices comprise 175 universal-listening items on Japanese singing audio from JVS-MuSiC (27 singers) and PJS (66 genre-diverse audio clips), covering singer attributes (gender, vocal range), song genre, key, tempo, and lyrics, including 25 MMAU-Pro multi-audio comparisons.

\begin{table*}[t]
\centering
\footnotesize
\setlength{\tabcolsep}{4pt}
\caption{MMAX-ja results (JA) for five LALMs, alongside paired scores of the same translated subset (JA$^-$: JA minus the extended items) in Japanese and in the original English (JA$^-$\,/\,EN), and human baselines from the original papers.}
\vspace{3pt}
\label{tab:exp:main}
\begin{tabular}{l cc cc cc cc cc}
\toprule
 & \multicolumn{2}{c}{MMAR} & \multicolumn{2}{c}{MMAU} & \multicolumn{2}{c}{MMAU-Pro MCQ} & \multicolumn{2}{c}{MMAU-Pro IF} & \multicolumn{2}{c}{MMAU-Pro Open} \\
\cmidrule(lr){2-3} \cmidrule(lr){4-5} \cmidrule(lr){6-7} \cmidrule(lr){8-9} \cmidrule(lr){10-11}
Model & JA & {\scriptsize JA$^-$\,/\,EN} & JA & {\scriptsize JA$^-$\,/\,EN} & JA & {\scriptsize JA$^-$\,/\,EN} & JA & {\scriptsize JA$^-$\,/\,EN} & JA & {\scriptsize JA$^-$\,/\,EN} \\
\midrule
Qwen2.5-Omni-7B~\cite{qwen25_omni_2025} & 0.658 & {\scriptsize 0.630\,/\,0.670} & 0.736 & {\scriptsize 0.730\,/\,0.751} & 0.560 & {\scriptsize 0.554\,/\,0.611} & 0.460 & {\scriptsize 0.460\,/\,0.644} & 1.962 & {\scriptsize 1.962\,/\,1.987} \\
Qwen3-Omni-30B-A3B-Instruct~\cite{qwen3_omni_2025} & 0.755 & {\scriptsize 0.740\,/\,0.729} & 0.762 & {\scriptsize 0.754\,/\,0.780} & 0.622 & {\scriptsize 0.618\,/\,0.640} & 0.816 & {\scriptsize 0.816\,/\,0.828} & 2.424 & {\scriptsize 2.424\,/\,2.411} \\
Nemotron-3-Nano-Omni-30B~\cite{nemotron3_omni_2026} & 0.642 & {\scriptsize 0.602\,/\,0.622} & 0.742 & {\scriptsize 0.747\,/\,0.760} & 0.581 & {\scriptsize 0.580\,/\,0.588} & 0.782 & {\scriptsize 0.782\,/\,0.724} & 1.846 & {\scriptsize 1.846\,/\,1.851} \\
Gemini 3.6 Flash & 0.753 & {\scriptsize 0.727\,/\,0.730} & 0.754 & {\scriptsize 0.745\,/\,0.778} & 0.654 & {\scriptsize 0.653\,/\,0.657} & 0.885 & {\scriptsize 0.885\,/\,0.897} & 2.438 & {\scriptsize 2.438\,/\,2.387} \\
Gemini 3.1 Pro & \textbf{0.846} & {\scriptsize 0.825\,/\,0.816} & \textbf{0.818} & {\scriptsize 0.805\,/\,0.811} & \textbf{0.728} & {\scriptsize 0.724\,/\,0.730} & \textbf{0.989} & {\scriptsize 0.989\,/\,0.989} & \textbf{2.662} & {\scriptsize 2.662\,/\,2.560} \\
\midrule
Human~\cite{mmau_2025,mmau_pro_2026} & N/A & {\scriptsize N/A\,/\,N/A} & N/A & {\scriptsize N/A\,/\,} 0.822 & N/A & {\scriptsize N/A\,/\,} 0.779 & N/A & {\scriptsize N/A\,/\,N/A} & N/A & {\scriptsize N/A\,/\,N/A} \\
\bottomrule
\end{tabular}
\vspace{-10pt}
\end{table*}

\subsection{Construction and Quality Inspection} \label{sec:quality-inspect}

Fig.~\ref{fig:overview} outlines the construction process featuring two human-in-the-loop tracks. The translation track localizes English items starting at the Translate block, while the extension track creates new ones using metadata from Japanese-sourced audio at the Generate block. Both draft items with an LLM, identify issues via human review (Review), and iterate a quality gate of LLM verification (Verify), human correction (Judge/Fix), and LLM regeneration until no unresolved flags remain. Judges confirm, modify, or reject flags; unconfirmed items return to the LLM.
We used a Gemma 4 model\footnote{\href{https://huggingface.co/google/gemma-4-31b-it}{huggingface.co/google/gemma-4-31b-it}}~\cite{google2026gemma4} throughout, with a human-curated bilingual glossary that keeps domain terms consistent across items. The Review block involved twelve reviewers, and one judge spent over 80 hours in the loop.

\vspace{2pt}
\noindent\textbf{Translation track.}
The Verify block flags every item on four criteria: semantic alignment, Japanese translation quality, original question flaws (e.g., duplicate options), and local knowledge (e.g., named traditional instruments). This \textit{cross-lingual verification} both ensures translation quality and detects defects in the originals, which we categorize following MMLU-Redux~\cite{mmlu_redux_2025}. The 7305 parallel items include 394 questionable items (5.4\%) and 231 local-knowledge ones (3.2\%); the former are mostly non-audio-dependent questions and missing correct answers, concentrated in MMAU-Pro's Acoustic Trend Estimation and Temporal Reasoning, and the latter are 83.5\% tied to Indian or Chinese culture, peaking in Socio-cultural Interpretation questions (20\%). Notably, 338 of the questionable items (85.8\%) do not appear in the previous study's audit set~\cite{orca2025}. 

\vspace{2pt}
\noindent\textbf{Extension track.}
The Verify block checks every synthesized item for Japanese quality, validity, and structural consistency. After convergence, the Benchmark block asks an LALM to answer each item with and without the audio. Accuracy with the audio measures difficulty, and the drop without the audio measures the audio's contribution. Items lacking either return to the quality gate. This rejects trivially solvable option structures, answer leakage, and items solvable without listening. 

\section{Experiments}
\label{sec:experiments}

\subsection{Experimental Setup}

\textbf{Target models.} We evaluated five recent LALMs: three open-weight models, Qwen2.5-Omni-7B (Qwen2.5) \cite{qwen25_omni_2025}, Qwen3-Omni-30B-A3B-Instruct (Qwen3) \cite{qwen3_omni_2025}, and Nemotron-3-Nano-Omni-30B-A3B-Reasoning-BF16 (Nemo3) \cite{nemotron3_omni_2026}, as well as two proprietary models, Gemini 3.6 Flash\footnote{\href{https://deepmind.google/models/model-cards/gemini-3-6-flash/}{deepmind.google/models/model-cards/gemini-3-6-flash/}} and Gemini 3.1 Pro\footnote{\href{https://deepmind.google/models/model-cards/gemini-3-1-pro/}{deepmind.google/models/model-cards/gemini-3-1-pro/}}. Thinking was disabled for Nemo3 and set to minimal for the Gemini models.

\vspace{5pt}
\noindent\textbf{Metrics.} Following the original benchmarks, we measure option-matching accuracy for multiple-choice questions (MCQs) and instruction-following accuracy for MMAU-Pro IF.
For open-ended questions (Open), we adopt gpt-oss-120b\footnote{\href{https://huggingface.co/openai/gpt-oss-120b}{huggingface.co/openai/gpt-oss-120b}} as the LLM judge.

\vspace{5pt}
\noindent\textbf{Evaluation protocol.} Models were evaluated on both MMAX-ja and the original English benchmarks, enabling paired item-level comparisons. JA evaluation used zero-shot templates translated from English. Across all settings, audio files were provided without modification.

\subsection{Validity of the Overall Benchmark}\label{sec:exp:validity}

The paired comparisons in Table~\ref{tab:exp:main} reveal minor gaps, confirming that the post-translation performance drop as reported in \cite{spanish_mmlu_2024} is smaller here.

Across MMAR, MMAU, and MMAU-Pro MCQ, the differences $\Delta$ ($\text{JA}^--\text{EN}$) due to translation stay within $|\Delta| \le 0.057$ for all five models, and $\le 0.033$ excluding Qwen2.5.
Exceptions in IF and Open include Qwen2.5's failure to follow Japanese prompts ($-0.184$) and LLM-judge scoring fluctuations for Gemini 3.1 Pro ($+0.102$).
We confirm consistency with external reports: on MMAU EN, Gemini 3.1 Pro's 0.811 matches the result in \cite{moss_audio_2026}, and Qwen3's 0.780 aligns with their reported 0.775 \cite{qwen3_omni_2025}.

To further examine cross-lingual consistency at the item level, we compared Qwen3's answers to the same items. It was correct in only one language for 13.6\% of the items, close to the 11.8\% we observed when merely reordering the English answer options \cite{robustness_lalm_2026}. Translation thus adds little instability.

\subsection{Validity of the Extended Items}\label{sec:exp:data-source}

On the extended soundscape items (INCE-J) in Table~\ref{tab:exp:data-source}, which account for 600 of the 775 items, every model scored higher than on the translated sets by a similar margin (0.12--0.15 on average), and only two models moved more than one rank position, both on MMAU. This parallel shift suggests that the extended items can benchmark the models as the translated items do. To further verify the extension, we applied the audio-contribution check of Section~\ref{sec:quality-inspect} to the final items using Qwen3. Removing the audio lowered its accuracy by 0.34 on the extended items and by 0.23 on the translated items. This confirms that the extended items assess audio understanding as the original items do.

On the extended singing items, in contrast, every model scored lower on MMAU and Pro MCQ than on their translated items, by 0.07--0.27 (Gemini 3.6 Flash, 0.745 to 0.480 on MMAU).
In these two benchmarks, the singing items ask about fine-grained musical attributes such as tempo, key, and vocal range. In MMAR, they instead ask about song style, and the two Gemini models scored no lower than on its translated items. To confirm this, we further grouped the singing items by what they ask. Three models answered every question on lyric content correctly, whereas no model exceeded 0.51 on the questions about key, tempo, and singer attributes together. The difficulty therefore lies in these musical attributes, not in understanding sung Japanese. Fine-grained musical-attribute perception in singing is thus a weakness shared by all five LALMs, one of the capability gaps that our regional extension can expose.

\begin{table}[t]
\centering
\footnotesize
\setlength{\tabcolsep}{3.5pt}
\caption{Comparison between translated and extended items.}
\vspace{3pt}
\label{tab:exp:data-source}
\begin{tabular}{lrccccc}
\toprule
 &  &  &  &  & \multicolumn{2}{c}{Gemini} \\
\cmidrule(lr){6-7}
Bench. & $n$ & Qwen2.5 & Qwen3 & Nemo3 & 3.6 Flash & 3.1 Pro \\
\midrule
\multicolumn{7}{l}{\textit{Translated} {\scriptsize \hspace{3pt} translated from the upstream benchmarks}} \\
MMAR & 1000   & 0.630 & 0.740 & 0.602 & 0.727 & \textbf{0.825} \\
MMAU & 1000   & 0.730 & 0.754 & 0.747 & 0.745 & \textbf{0.805} \\
Pro MCQ & 4593   & 0.554 & 0.618 & 0.580 & 0.653 & \textbf{0.724} \\
\midrule
\multicolumn{7}{l}{\textit{Extended: Soundscapes} {\scriptsize \hspace{3pt} Japanese environmental sounds (INCE-J)}} \\
MMAR & 200    & 0.825 & 0.880 & 0.875 & 0.885 & \textbf{0.945} \\
MMAU & 200    & 0.820 & 0.845 & 0.765 & 0.870 & \textbf{0.930} \\
Pro MCQ & 200    & 0.715 & 0.750 & 0.655 & 0.725 & \textbf{0.865} \\
\midrule
\multicolumn{7}{l}{\textit{Extended: Singing voices} {\scriptsize \hspace{3pt} Japanese singing corpora (JVS-MuSiC, PJS)}} \\
MMAR & 50     & 0.540 & 0.560 & 0.500 & 0.740 & \textbf{0.880} \\
MMAU & 50     & 0.520 & 0.580 & 0.560 & 0.480 & \textbf{0.620} \\
Pro MCQ & 75   & 0.480 & 0.520 & 0.493 & 0.520 & \textbf{0.600} \\
\bottomrule
\end{tabular}
\vspace{-5pt}
\end{table}

\subsection{Questionable Items Skew Benchmark Scores}\label{sec:exp:questionable}
The questionable items concentrate in MMAU-Pro's Temporal Reasoning (Section~\ref{sec:quality-inspect}).
To identify the sub-category-level impact, we compared its \textit{Flagged} and \textit{Non-flagged} subsets.
As Table~\ref{tab:exp:q_tempo_reason} shows, Qwen2.5 drops from first on Non-flagged to last on Flagged, whereas Nemo3 does the reverse: its preference for definitive options over ``Not enough information'' artificially lifts its Flagged score to the top.
Hence, questionable items can flip sub-category rankings.

Because the questionable items account for 5.4\% of all 7305 original items, we rescored all five LALMs with and without them. The rescoring results show that model rankings were unchanged, whereas overall scores moved by up to a non-negligible 2.0 pt. Our curated list can thus support more accurate measurement of model ability.

\begin{table}[t]
\centering
\footnotesize
\setlength{\tabcolsep}{4pt}
\caption{Accuracy on the MMAU-Pro Temporal Reasoning subset ($562$ items). {Flagged}: the $192$ questionable items; {Non-flagged}: the other $370$.}
\vspace{3pt}
\label{tab:exp:q_tempo_reason}
\begin{tabular}{l c c c c c c}
\toprule
Subset & $n$ & Qwen2.5 & Qwen3 & Nemo3 & 3.6 Flash & 3.1 Pro \\
\midrule
Flagged & 192 & 0.250 & 0.307 & {0.599} & 0.490 & 0.536 \\
Non-flagged & 370 & {0.678} & 0.646 & 0.522 & 0.576 & 0.659 \\
\bottomrule
\end{tabular}
\vspace{-5pt}
\end{table}

\subsection{Impact of Local-Knowledge Items}\label{sec:exp:culture}
To assess the impact of local-knowledge items, we compared a \textit{knowledge-based} subset (the 179 MCQs among the 231 items of Section~\ref{sec:quality-inspect}) against a baseline group (the 6414 other translated MCQs).

Over all items in Table~\ref{tab:exp:culture}, the differences ($\Delta$) between the two groups vary by model. However, 86\% of the knowledge-based subset are music items, against 28\% of the baseline, so we also compared the two groups within music items. There, all five models scored lower on the knowledge-based subset, by 0.08 on average ($p = 0.005$, permutation test). This indicates that requiring local knowledge adds difficulty beyond listening. Targeting local knowledge can thus confound audio understanding evaluation, supporting our design in Section~\ref{sec:mmax-ja}.

\begin{table}[t]
\centering
\footnotesize
\setlength{\tabcolsep}{4pt}
\caption{Accuracy on the local-knowledge MCQs ({Knowledge}) and the other translated MCQs ({Baseline}); $\Delta$ is their difference.}
\vspace{3pt}
\label{tab:exp:culture}
\begin{tabular}{l c c c c c c}
\toprule
Subset & $n$ & Qwen2.5 & Qwen3 & Nemo3 & 3.6 Flash & 3.1 Pro \\
\midrule
\multicolumn{7}{l}{\textit{All items}} \\
Baseline & 6414 & 0.592 & 0.658 & 0.610 & 0.680 & 0.753 \\
Knowledge & 179 & 0.615 & 0.642 & 0.559 & 0.609 & 0.682 \\
\hspace*{1em}$\Delta$ &  & $+0.023$ & $-0.015$ & $-0.051$ & $-0.071$ & $-0.072$ \\
\midrule
\multicolumn{7}{l}{\textit{Music items}} \\
Baseline & 1804 & 0.656 & 0.714 & 0.662 & 0.697 & 0.757 \\
Knowledge & 154 & 0.617 & 0.630 & 0.558 & 0.597 & 0.688 \\
\hspace*{1em}$\Delta$ &  & $-0.039$ & $-0.084$ & $-0.104$ & $-0.099$ & $-0.068$ \\
\bottomrule
\end{tabular}
\vspace{-5pt}
\end{table}

\section{Conclusion}
\label{sec:conclusion}

We presented MMAX-ja, an 8080-item Japanese audio understanding benchmark suite that localizes MMAU, MMAU-Pro, and MMAR and extends them with Japanese-sourced sounds, testing how universal auditory perception applies to regional sounds.
Evaluations of five LALMs showed consistent performance before and after translation. The extended items followed the same trend across models, remained grounded in listening, and exposed a capability gap in fine-grained singing perception.
Our cross-lingual verification also audited the upstream benchmarks, identifying 394 questionable and 231 local-knowledge items. The questionable items distorted sub-category scores, and local-knowledge ones added difficulty beyond listening.
We release MMAX-ja and the curated item lists to support reliable LALM evaluation in Japan.


\bibliographystyle{IEEEbib}
{\small
\bibliography{strings,refs}

@article{orca2025,
  title         = {{ORCA: Open-ended Response Correctness Assessment for Audio Question Answering}},
  author        = {Sedl{\'a}{\v c}ek, {\v S}imon and Barahona, Sara and Bola{\~n}os, Cecilia and others},
  journal       = j_tacl,
  volume        = {14},
  pages         = {2213--2233},
  year          = {2026},
  doi           = {10.1162/tacl.a.798},
  eprint        = {2512.09066},
  archiveprefix = arxiv_prefix,
  url           = {https://arxiv.org/abs/2512.09066}
}

@inproceedings{mmlu_redux_2025,
  title     = {Are We Done with {MMLU}?},
  author    = {Gema, Aryo Pradipta  and
      Leang, Joshua Ong Jun  and
      Hong, Giwon  and others},
  booktitle = proc_naacl,
  pages     = {5069--5096},
  year      = {2025},
  url       = {https://aclanthology.org/2025.naacl-long.262/}
}

@inproceedings{robustness_lalm_2026,
  title         = {Robustness Assessment of Large Audio Language Models in Multiple-choice Evaluation},
  author        = {L{\'o}pez, Fernando and Kesiraju, Santosh and Luque, Jordi},
  booktitle     = proc_interspeech,
  year          = {2026},
  note          = {To appear},
  eprint        = {2510.04584},
  archiveprefix = arxiv_prefix,
  url           = {https://arxiv.org/abs/2510.04584}
}

@article{all_that_glitters_2026,
  title         = {All That Glitters Is Not Audio: Rethinking Text Priors and Audio Reliance in Audio-Language Evaluation},
  author        = {Foo, Leonardo Haw-Yang and Yang, Chih-Kai and Li, Chen-An and Lu, Ke-Han and Lee, Hung-yi},
  journal       = {arXiv preprint arXiv:2604.24401},
  year          = {2026},
  eprint        = {2604.24401},
  archiveprefix = arxiv_prefix,
  url           = {https://arxiv.org/abs/2604.24401}
}

@inproceedings{omni_r1_2025,
  title     = {Omni-{R1}: Do You Really Need Audio to Fine-Tune Your Audio {LLM}?},
  author    = {Rouditchenko, Andrew and Bhati, Saurabhchand and Araujo, Edson and Thomas, Samuel and Kuehne, Hilde and Feris, Rogerio and Glass, James},
  booktitle = proc_asru,
  pages     = {1--7},
  year      = {2025},
  doi       = {10.1109/ASRU65441.2025.11434780},
  url       = {https://ieeexplore.ieee.org/document/11434780}
}

@article{kvoicebench_2026,
  title         = {{KVoiceBench, KOpenAudioBench, and KMMAU}: Agent-Driven Korean Speech Benchmarks for Evaluating SpeechLMs},
  author        = {Kim, Haechan and Chung, Seungjun and Park, Inkyu and Lee, Jihoo and Lee, Jonghyun},
  journal       = {arXiv preprint arXiv:2605.27984},
  year          = {2026},
  eprint        = {2605.27984},
  archiveprefix = arxiv_prefix,
  url           = {https://arxiv.org/abs/2605.27984}
}

@inproceedings{global_mmlu_2025,
  title     = {Global {MMLU}: Understanding and Addressing Cultural and Linguistic Biases in Multilingual Evaluation},
  author    = {Singh, Shivalika and Romanou, Angelika and Fourrier, Cl{\'e}mentine and others},
  booktitle = proc_acl,
  pages     = {18761--18799},
  year      = {2025},
  url       = {https://aclanthology.org/2025.acl-long.919/}
}

@inproceedings{spanish_mmlu_2024,
  title         = {Spanish and {LLM} Benchmarks: Is {MMLU} Lost in Translation?},
  author        = {Ortiz, Irene Plaza and Melero, Nina and del Pozo, Cristina and Conde, Javier and Reviriego, Pedro and Rocher, Marina Mayor and Grandury, Mar{\'\i}a},
  booktitle     = proc_gaclm,
  pages         = {104--108},
  year          = {2025},
  doi           = {10.1109/GACLM67198.2025.11232191},
  eprint        = {2406.17789},
  archiveprefix = arxiv_prefix,
  url           = {https://ieeexplore.ieee.org/document/11232191}
}

@inproceedings{icelandic_who_2026,
  title         = {Who Benchmarks the Benchmarks? A Case Study of {LLM} Evaluation in Icelandic},
  author        = {Ingimundarson, Finnur {\'A}g{\'u}st and Fridriksdottir, Steinunn Rut and {\'A}rmannsson, Bjarki and Nowenstein, Iris and Steingr{\'i}msson, Stein{\th}{\'o}r},
  booktitle     = proc_lrec,
  pages         = {4702--4715},
  year          = {2026},
  doi           = {10.63317/5nxcp3zw7vdz},
  eprint        = {2603.16406},
  archiveprefix = arxiv_prefix,
  url           = {https://aclanthology.org/2026.lrec-1.369/}
}

@inproceedings{translation_errors_2026,
  title         = {Quantifying the Impact of Translation Errors on Multilingual {LLM} Evaluation},
  author        = {Thellmann, Klaudia and Stadler, Bernhard and F{\"a}rber, Michael and Lehmann, Jens},
  booktitle     = proc_acl,
  pages         = {41311--41334},
  year          = {2026},
  doi           = {10.18653/v1/2026.acl-long.1916},
  eprint        = {2605.24904},
  archiveprefix = arxiv_prefix,
  url           = {https://aclanthology.org/2026.acl-long.1916/}
}

@inproceedings{mmau_2025,
  title         = {{MMAU}: A Massive Multi-Task Audio Understanding and Reasoning Benchmark},
  author        = {Sakshi and Tyagi, Utkarsh and Kumar, Sonal and Seth, Ashish and Selvakumar, Ramaneswaran and Nieto, Oriol and Duraiswami, Ramani and Ghosh, Sreyan and Manocha, Dinesh},
  booktitle     = proc_iclr,
  year          = {2025},
  eprint        = {2410.19168},
  archiveprefix = arxiv_prefix,
  url           = {https://proceedings.iclr.cc/paper_files/paper/2025/hash/d36f208919582785db965fe648b9fe59-Abstract-Conference.html}
}

@inproceedings{mmar_2025,
  title         = {{MMAR}: A Challenging Benchmark for Deep Reasoning in Speech, Audio, Music, and Their Mix},
  author        = {Ma, Ziyang and Ma, Yinghao and Zhu, Yanqiao and others},
  booktitle     = proc_neurips,
  year          = {2025},
  eprint        = {2505.13032},
  archiveprefix = arxiv_prefix,
  url           = {https://openreview.net/forum?id=fgmrBJemlQ}
}

@article{mmau_pro_2026,
  title         = {{MMAU-Pro}: A Challenging and Comprehensive Benchmark for Holistic Evaluation of Audio General Intelligence},
  author        = {Kumar, Sonal and Sedl{\'a}{\v c}ek, {\v S}imon and Lokegaonkar, Vaibhavi and others},
  journal       = j_aaai,
  volume        = {40},
  number        = {27},
  pages         = {22688--22697},
  year          = {2026},
  doi           = {10.1609/aaai.v40i27.39430},
  eprint        = {2508.13992},
  archiveprefix = arxiv_prefix,
  url           = {https://ojs.aaai.org/index.php/AAAI/article/view/39430}
}

@article{exam2_2026,
  title         = {{EXAM}$^2$: Extending Audio Understanding in Multilingual and Multimodal Analysis},
  author        = {Wang, Jiawen and Gao, Xiaoxue and Pang, Zi Haur and Chen, Nancy F.},
  journal       = {arXiv preprint arXiv:2608.23758},
  year          = {2026},
  eprint        = {2608.23758},
  archiveprefix = arxiv_prefix,
  url           = {https://arxiv.org/abs/2608.23758}
}

@article{globeaudio_2026,
  title         = {{GlobeAudio}: A Multilingual Multicultural Benchmark for Naturalistic Evaluation of Large Audio-Language Models},
  author        = {Tan, Ryner and Zhang, Wenxuan},
  journal       = {arXiv preprint arXiv:2606.08194},
  year          = {2026},
  eprint        = {2606.08194},
  archiveprefix = arxiv_prefix,
  url           = {https://arxiv.org/abs/2606.08194}
}

@article{parsa_bench_2026,
  title         = {{PARSA-Bench}: A Comprehensive Persian Audio-Language Model Benchmark},
  author        = {Ranjbar Kalahroodi, Mohammad Javad and Amini, Mohammad and Bathayan, Parmis and Faili, Heshaam and Shakery, Azadeh},
  journal       = {arXiv preprint arXiv:2603.14456},
  year          = {2026},
  eprint        = {2603.14456},
  archiveprefix = arxiv_prefix,
  url           = {https://arxiv.org/abs/2603.14456}
}

@inproceedings{zhao2026speechworthy,
  title         = {Speech-Worthy Alignment for Japanese Speech{LLM}s via Direct Preference Optimization},
  author        = {Zhao, Mengjie and Liu, Lianbo and Fujita, Yusuke and Shi, Hao and Gao, Yuan and Koshkin, Roman and Sudo, Yui},
  booktitle     = proc_interspeech,
  year          = {2026},
  note          = {To appear},
  eprint        = {2603.12565},
  archiveprefix = arxiv_prefix,
  url           = {https://arxiv.org/abs/2603.12565}
}

@misc{voicebench_ja,
  title        = {{VoiceBench-ja}},
  author       = {{SB Intuitions Corp.}},
  year         = {2025},
  howpublished = {\url{https://huggingface.co/datasets/sbintuitions/voicebench-ja}},
  note         = {Accessed: 2026-09-15}
}

@article{qwen25_omni_2025,
  title         = {{Qwen2.5-Omni} Technical Report},
  author        = {Xu, Jin and Guo, Zhifang and He, Jinzheng and others},
  journal       = {arXiv preprint arXiv:2503.20215},
  year          = {2025},
  eprint        = {2503.20215},
  archiveprefix = arxiv_prefix,
  url           = {https://arxiv.org/abs/2503.20215}
}

@article{qwen3_omni_2025,
  title         = {{Qwen3-Omni} Technical Report},
  author        = {Xu, Jin and Guo, Zhifang and Hu, Hangrui and others},
  journal       = {arXiv preprint arXiv:2509.17765},
  year          = {2025},
  eprint        = {2509.17765},
  archiveprefix = arxiv_prefix,
  url           = {https://arxiv.org/abs/2509.17765}
}

@article{nemotron3_omni_2026,
  title         = {{Nemotron 3 Nano Omni}: Efficient and Open Multimodal Intelligence},
  author        = {Deshmukh, Amala Sanjay and Chumachenko, Kateryna and Rintamaki, Tuomas and others},
  journal       = {arXiv preprint arXiv:2604.24954},
  year          = {2026},
  eprint        = {2604.24954},
  archiveprefix = arxiv_prefix,
  url           = {https://arxiv.org/abs/2604.24954}
}

@misc{google2026gemma4,
  author       = {{Google}},
  title        = {Gemma 4: Our Most Capable Open Models to Date},
  year         = {2026},
  howpublished = {\url{https://blog.google/innovation-and-ai/technology/developers-tools/gemma-4/}},
  note         = {Google Blog. Accessed: 2026-09-10}
}

@misc{incej_sound100,
  author       = {{Ministry of the Environment, Government of Japan}},
  title        = {{100 Soundscapes of Japan}},
  year         = {1996},
  howpublished = {Sound library distributed by The Institute of Noise Control Engineering of Japan (INCE/J), \url{https://www.ince-j.or.jp/sound}},
  note         = {Accessed: 2026-09-10}
}

@article{tamaru2020jvsmusic,
  title         = {{JVS-MuSiC}: Japanese multispeaker singing-voice corpus},
  author        = {Tamaru, Hiroki and Takamichi, Shinnosuke and Tanji, Naoko and Saruwatari, Hiroshi},
  journal      = {arXiv preprint arXiv:2001.07044},
  year          = {2020},
  eprint        = {2001.07044},
  archiveprefix = arxiv_prefix,
  primaryclass  = {eess.AS},
  url           = {https://arxiv.org/abs/2001.07044}
}

@article{koguchi2020pjs,
  title         = {{PJS}: phoneme-balanced Japanese singing voice corpus},
  author        = {Koguchi, Junya and Takamichi, Shinnosuke},
  journal      = {arXiv preprint arXiv:2006.02959},
  year          = {2020},
  eprint        = {2006.02959},
  archiveprefix = arxiv_prefix,
  primaryclass  = {eess.AS},
  url           = {https://arxiv.org/abs/2006.02959}
}

@article{moss_audio_2026,
  title         = {{MOSS-Audio} Technical Report},
  author        = {Yang, Chen and Yu, Chufan and Chen, Hanfu and Zhu, Jie and others},
  journal       = {arXiv preprint arXiv:2606.01802},
  year          = {2026},
  eprint        = {2606.01802},
  archiveprefix = arxiv_prefix,
  url           = {https://arxiv.org/abs/2606.01802}
}

@string{proc_interspeech = "Proc. Interspeech"}

@string{proc_asru        = "Proc. IEEE ASRU"}

@string{proc_iclr        = "Proc. ICLR"}

@string{proc_neurips     = "Proc. NeurIPS"}

@string{proc_acl         = "Proc. ACL"}

@string{proc_naacl       = "Proc. NAACL"}

@string{proc_lrec        = "Proc. LREC"}

@string{proc_gaclm       = "Proc. IEEE GACLM"}

@string{j_tacl = "Transactions of the Association for Computational Linguistics"}

@string{j_aaai = "Proc. AAAI"}

@string{arxiv        = "arXiv preprint"}

@string{arxiv_prefix = "arXiv"}
}

\end{document}